\documentclass[11pt]{article}
\usepackage[T1]{fontenc}
\usepackage{amsmath,amssymb,amsthm}
\usepackage[margin=1in]{geometry}
\usepackage[hidelinks]{hyperref}
\newtheorem{theorem}{Theorem}[section]
\newtheorem{lemma}[theorem]{Lemma}
\newtheorem{proposition}[theorem]{Proposition}
\newtheorem{corollary}[theorem]{Corollary}
\theoremstyle{definition}
\newtheorem{definition}[theorem]{Definition}
\theoremstyle{remark}
\newtheorem{remark}[theorem]{Remark}
\newcommand{\Pre}{\operatorname{Pre}_{\mathrm I}}
\newcommand{\Win}{\mathcal W}
\newcommand{\Phase}{\mathcal H}
\newcommand{\Inf}{\operatorname{Inf}}
\newcommand{\Fin}{\operatorname{Fin}}
\newcommand{\parity}{\operatorname{par}}
\newcommand{\CK}{\omega_1^{\mathrm{CK}}}

\newcommand{\upharp}{\mathbin{\upharpoonright}}

\newcommand{\ignore}[1]{}
\title{Extremal Fixed Points for\protect\\
Rabin, Streett, and \(\Delta^0_3\) Games}
\author{Charanjit S. Jutla \\ IBM T. J. Watson Research Center}
\date{}
\begin{document}
\maketitle

\begin{center}
\small\itshape
Dedicated to the memory of Professor Ernest Allen Emerson,\\
Turing Award laureate.
\end{center}

\begin{abstract}
The nonemptiness construction of Emerson and Jutla for pairs tree
automata admits an explicit scalar modal $\mu$-calculus presentation.
For $k$ Rabin pairs, we give a formula on the original arena of size
$2^{O(k\log(k+1))}$ and fixed-point nesting depth at most $2k+1$.
We construct strategies for both players directly; Boolean duality
then gives a Streett formula and recovers the deterministic
$(mk)^{O(k)}$ nonemptiness bound for both acceptance conditions
on automata with $m$ states.
The same strategy support a recursion along
countable Hausdorff difference ranks over $F_\sigma$ sets. At a
limit, closed pieces on which a lower payoff agrees with the limit
payoff determine the opponent's switching strategy. This yields
positive well-founded infinitary formulas and determinacy for all
$\Delta^0_3$ payoffs on countable game trees, without invoking Borel
determinacy or Martin's covering construction. We relate these
formulas to the established characterization of Bradfield, Duparc,
and Quickert. The computational bounds and pointclass
characterizations are attributed to the earlier work; the emphasis
is on the explicit parameterized formulas and their strategy proofs.
\end{abstract}

\section{Introduction}

Emerson and Jutla's \emph{The Complexity of Tree Automata and Logics
of Programs} (EJ88), first presented at FOCS 1988~\cite{EJ88,J90,EJ99} is the
starting point of this paper. That work gives deterministic
$(mk)^{O(k)}$ algorithms for nonemptiness of tree automata with
Rabin's pairs condition~\cite{Rabin69} and Streett's complemented
pairs condition~\cite{Streett81}, with $m$ states and $k$ acceptance pairs, and
establishes NP-completeness and coNP-completeness, respectively.
Its pairs algorithm uses a least fixed point, a greatest fixed point
inside a restricted transition diagram, and a recursive call with
one fewer acceptance pair. This organization suggests an explicit
formula for the winning states of the associated game.

The motivation for pursuing that formula comes from
\emph{Tree Automata, Mu-Calculus and Determinacy} (EJ91)~\cite{EJ91}.
There, extremal fixed points characterize the winning regions of
both players in parity games, and the two formulas are Boolean
duals. Their strategic meanings prove determinacy. A separate ranking
argument establishes history-free strategies. EJ91 also gives dual
fixed-point descriptions for $F_\sigma$ games. These results suggest
a program: express the winning conditions by positive operators,
identify their extremal fixed points, and prove directly that the
resulting complementary sets carry the required strategies.

We follow this program in two settings. For finite Rabin games,
we make the restricted-diagram calculation of~\cite{EJ88,J90,EJ99}
explicit by retaining a domain parameter $D$ and a successful stopping set
$H$ in every recursive call. The lower game must remain in the
same greatest-fixed-point region as the surrounding phase. This
requirement is essential: independently winning two objectives
does not in general provide one strategy winning their conjunction.
The resulting expression expands to a finite scalar modal
$\mu$-calculus formula on the original arena. Its size and nesting
depth recover the earlier nonemptiness bound through ordinary
model checking. Swapping the players and negating gives the
corresponding Streett formula.

For arbitrary $\Delta^0_3$ payoffs, finite pair removal is replaced
by descent through a countable Hausdorff difference code over
$F_\sigma$ sets. Successor stages use closed constituents and a
complementary lower solver. Limit stages require more than an
increasing union of earlier winning regions: the lower formulas
must retain the current stopping parameter. The difference code
also supplies closed pieces on which a lower payoff agrees with
the limit payoff. That agreement is exactly what permits an
opponent strategy to switch between lower games. The construction
therefore proves the strategic meaning of both complementary
fixed points at every countable rank.

The resulting general characterization belongs to established
work. Bradfield~\cite[Theorem~8]{Bradfield03} identifies the finite
difference levels under the game quantifier with finite alternation
levels of $\mu$-arithmetic, using a generalized Wolfe argument.
Bradfield, Duparc, and Quickert~\cite[Theorem~3]{BDQ05} extend that
characterization through recursive difference ordinals and obtain
the game quantifier on effective $\Delta^0_3$; the result is also
used in~\cite{ALP24}. We do not claim a new pointclass equality or
an improved nonemptiness bound. The purpose here is to connect the
EJ88 paper's~\cite{EJ88,J90,EJ99} recursion with the EJ91 paper's method in a single explicit
presentation, including positive stopping parameters, the
countable-limit argument, and strategies for both players.

Section~\ref{sec:rabin} gives the finite Rabin formulas and their
strategy proof. Section~\ref{sec:finite-complexity} treats size,
Streett duality, and automata nonemptiness. Section~\ref{sec:boundary} treats least and greatest fixpoints as coarse boundaries, a topological concept.
Sections~\ref{sec:difference}--\ref{sec:transfinite} give the
countable difference construction. Section~\ref{sec:bradfield}
explains its relation to infinitary syntax and Bradfield's
characterization. Appendix~\ref{app:limit-example} illustrates why a
limit solver must retain its stopping parameter.
Appendix~\ref{app:ramsey} gives homogeneous-subtree characterizations
of finite parity and Rabin games and their finite graph certificates, a Ramsey characterization.

\section{Games, fixed points, and stopping parameters}\label{sec:prelim}

Let \(\mathcal A=(V_{\mathrm I}\sqcup V_{\mathrm {II}},E)\)
be a finite game graph with at least one outgoing edge at every
vertex. The graph may in particular be bipartite by ownership.
A strategy selects a legal successor at each finite history owned
by its player. It is winning if every play consistent with it
satisfies that player's objective. Write $\Inf(C)$ for the
condition of visiting $C$ infinitely often and $\Fin(C)$ for
visiting it only finitely often.
Let \(J\subseteq\{1,\ldots,k\}\) index Rabin pairs~\cite{Rabin69}
\((R_i,G_i)\), where \(R_i=\mathrm{RED}_i\) and
\(G_i=\mathrm{GREEN}_i\). Following Section~2.2 of \cite{EJ99}, the payoff for I is
\begin{equation}\label{eq:payoff}
 \Phi_J=\bigvee_{i\in J}
              \bigl(\Fin(R_i)\wedge\Inf(G_i)\bigr).
\end{equation}
Equivalently, the paper writes \(FGP_i\wedge GFQ_i\), with
\(P_i=\neg R_i\) and \(Q_i=G_i\).

For $X\subseteq V=V_{\mathrm I}\sqcup V_{\mathrm {II}}$, the
\emph{controllable predecessor} $\Pre X$ is the set of vertices
from which player I can ensure that the next vertex belongs to
$X$, regardless of player II's choice.
\ignore{Explicitly,
\[
\begin{aligned}
 \Pre X={}&\{s\in V_{\mathrm I}:\exists t\in X\;(s,t)\in E\}\\
 &{}\cup\{s\in V_{\mathrm {II}}:
                  \forall t\;((s,t)\in E\Rightarrow t\in X)\}.
\end{aligned}
\]
Thus an I vertex needs at least one successor in $X$, whereas
a II vertex must have every successor in $X$.
}
To write this operator in modal notation, let $\mathsf I$ and
$\mathsf {II}$ be atomic propositions true exactly at vertices
of $V_{\mathrm I}$ and $V_{\mathrm {II}}$, respectively.
The formula $\Diamond X$ holds at a vertex if some successor
belongs to $X$, and $\Box X$ holds if every successor belongs
to $X$. Identifying formulas with their sets of satisfying
vertices, the controllable predecessor is therefore
\begin{equation}\label{eq:pre}
 \Pre X=(\mathsf I\wedge\Diamond X)
               \vee(\mathsf {II}\wedge\Box X),
\end{equation}
which is monotone in $X$. The operator
$\operatorname{Pre}_{\mathrm {II}}$ is defined by exchanging
the two players. We write $\operatorname{Pre}_P$ when the
designated player is $P$.

In the original Rabin game, plays are infinite and $\Phi_J$
completely specifies which plays I wins. There is no additional
finite winning event. The recursion solves more general auxiliary
tasks, so that the solution of one task can be used inside another.
The two additional arguments $D$ and $H$ are both subsets of
the original arena's vertex set $V=V_{\mathrm I}\sqcup V_{\mathrm{II}}$:
\begin{itemize}
\item $D$ is the \emph{allowed region} for the current auxiliary
      task, also called its domain. Until that task finishes,
      I must keep the play in $D$.
\item $H$ is its \emph{target set}. Reaching a vertex of $H$
      while still in $D$ completes the auxiliary task successfully.
      Membership in $H$ by itself says nothing about whether
      $\Phi_J$ holds on the eventual infinite play.
\end{itemize}
These sets are supplied as parameters to the auxiliary solver;
they are not extra acceptance pairs or sets assumed to be winning
in the original game. The graph, its edges, and the owners of
vertices remain the same. In particular, an edge leaving $D$
is not silently deleted: taking it before a successful target
visit loses the auxiliary task for I.

\begin{definition}[Auxiliary stopped game]\label{def:stopped-game}
For $J\subseteq\{1,\ldots,k\}$ and $D,H\subseteq V$, the
auxiliary stopped game is played on the original arena with
the following rules:
\begin{itemize}
\item Leaving \(D\), or starting outside \(D\), loses immediately
      for I in the auxiliary game.
\item Reaching \(D\cap H\) wins the auxiliary game immediately.
\item If neither stop occurs, the infinite play is won by I
      in the auxiliary game exactly when it satisfies \(\Phi_J\).
\end{itemize}
The domain test comes first, so \(H\setminus D\) is losing.
After a successful stop, no further condition is imposed by that
auxiliary game. Equivalently, extend a play arbitrarily after a
stop and write it as $\rho=s_0s_1\cdots$. The auxiliary winning
condition is
\[
 \left(\exists n\;\left[s_n\in H\ \wedge\
                         \forall j\le n\;s_j\in D\right]\right)
 \ \vee\
 \left(\left[\forall n\;s_n\in D\right]
                       \wedge(\rho\models\Phi_J)\right).
\]
Thus I must either reach the target through the allowed region,
or remain in the allowed region forever and satisfy $\Phi_J$.
Only $D\cap H$ can be a successful target; replacing $H$ by
$D\cap H$ does not change the auxiliary game.
\end{definition}

For example, let $D=\{a,b,c\}$ and $H=\{c\}$, and suppose
the arena permits the moves $a\to b$ and $b\to a,c,d$, with
$d\notin D$. A play beginning $a,b,c$ successfully completes
the auxiliary task at $c$. A play beginning $a,b,d$ loses that
task at $d$. The infinite play $a,b,a,b,\ldots$ never stops,
so it wins the task exactly when it satisfies $\Phi_J$.

For $D=V$, the auxiliary objective can equivalently be
written on infinite plays as
\[
                         \Phi_J\vee F H,
\]
where $F H$ means that some finite position belongs to $H$.
This is the modified pairs condition used in Lemma~4.2
of~\cite{EJ99}. Setting $D=V$ and $H=\varnothing$ removes
both stopping rules and recovers exactly the original objective
$\Phi_J$.

Winning the auxiliary game does not in general imply winning
the original game. For example, consider the forced moves
$a\to h\to b\to b\to\cdots$, with the single Rabin pair
$R_1=\varnothing$, $G_1=\{h\}$. The original objective is
$\Inf(\{h\})$, which the unique infinite play violates.
Nevertheless, for $D=V$ and $H=\{h\}$, I wins the auxiliary
task from $a$ by reaching $h$.

The auxiliary objective retains $\Phi_J$ for plays that never
stop because such a play must still have a specified outcome.
In the recursion, this has a useful meaning: a lower strategy
either reaches its target and returns control to the surrounding
strategy, or runs forever and itself satisfies the required
infinite condition. A successful stop alone supplies no guarantee
about the continuation of the original play. If $H=\varnothing$,
an auxiliary winning strategy does win the original game, while
also keeping the play inside $D$. More generally, if every vertex
of $D\cap H$ is known to be winning for the original game, one
can switch there to an original winning strategy; the Rabin
condition is unaffected by a finite prefix. This is a sufficient
condition for composition, not an assumption on arbitrary $H$.

For example, a lower call in the formula below is
$\Win_{J\setminus\{i\}}(Z,H\cup G_i)$. Here the allowed
region is the current set $Z$, and the task is to reach $H$ or
$G_i$ within $Z$, or to stay in $Z$ and win using a remaining
pair. Reaching $G_i$ completes that lower task; the actual play
continues under the surrounding strategy. The fixed-point argument establishes
that the assembled infinite play satisfies the original Rabin
condition.


Fixed-point variables range over sets of positions. For a monotone
operator $f:\mathcal P(V)\to\mathcal P(V)$, its least fixed point
is obtained from $X^0=\varnothing$ by
\[
 X^{\xi+1}=f(X^\xi),\qquad
 X^\lambda=\bigcup_{\xi<\lambda}X^\xi.
\]
Greatest fixed points start at $V$ and use intersections at limits.
On a finite arena there are at most $|V|$ strict changes for a
fixed environment of the other variables. On a countable tree,
transfinite approximants may be required. An element first entering
a least fixed point has a successor entry rank; an element removed
from a greatest fixed point similarly has a successor deletion rank.
These ranks will control the strategy constructions.

Negation of a positive fixed-point formula exchanges $\mu$ and
$\nu$, conjunction and disjunction, and the two controllable
predecessors. In particular,
\[
 V\setminus\operatorname{Pre}_{\mathrm I}(V\setminus X)
             =\operatorname{Pre}_{\mathrm {II}}X.
\]

\section{Scalar formulas for Rabin games}\label{sec:rabin}

Every displayed \(\Win\) or \(\Phase\) belowe is an abbreviation
for a syntactic expression, sometimes with subscripts.
As the base case, for no remaining pairs (i.e. empty set in the subscript below representing pairs), use ordinary constrained reachability:
\begin{equation}\label{eq:base}
 \boxed{\quad
 \Win_\varnothing(D,H)
    =\mu X.\;D\wedge(H\vee\Pre X).
 \quad}
\end{equation}
For nonempty \(J\), recursively define
\begin{equation}\label{eq:outer}
 \boxed{\quad
 \Win_J(D,H)=\mu Y.\;D\wedge
       \left(H\vee\bigvee_{i\in J}\Pre\Phase_{J,i}(D,H,Y)\right).
 \quad}
\end{equation}
Here the phase expression is
\begin{equation}\label{eq:inner}
 \boxed{\quad
 \begin{aligned}
 \Phase_{J,i}(D,H,Y)=\nu Z.\;D\wedge\bigl[H\vee
       \bigl(& (\neg R_i\vee Y)\wedge\Pre Z\\[-1mm]
             &\wedge\Win_{J\setminus\{i\}}(Z,H\vee G_i)
       \bigr)\bigr].
 \end{aligned}
 \quad}
\end{equation}
 Expand recursively and rename bound
variables freshly at every copy. Each call removes one pair and
eventually reaches \eqref{eq:base}; thus this is an ordinary
finite scalar formula. 
All bound-variable occurrences and all
occurrences of \(D,H,Y\) are positive. Only the fixed color
predicates \(R_i\) are negated.

\begin{theorem}\label{thm:main}
The denotation of \(\Win_J(D,H)\) is exactly I's winning region
for the auxiliary stopped game of Definition~\ref{def:stopped-game}
in Section~\ref{sec:prelim}. In particular, the
winning region for the unstopped Rabin game is
\begin{equation}\label{eq:answer}
 \boxed{\qquad
       W_{\mathrm I}=\Win_{\{1,\ldots,k\}}(\top,\bot).
 \qquad}
\end{equation}
The formulas are evaluated on the original arena; no monitor
states are added.
\end{theorem}

The most consequential argument in \eqref{eq:inner} is the first
argument \(Z\) of the lower solver. It means that the lower-pair
strategy must remain inside the same phase region, even when it
reaches \(G_i\). Using the whole arena for that argument would
lose this compatibility. The separate \(\Pre Z\) clause permits
an actual move after reaching \(G_i\), so repeated immediate
GREEN stops cannot count as infinitely many visits without time
advancing.

\subsection{The OR-state form}
\label{sec:or-state-form}

On the OR--AND--OR representation used in~\cite{EJ99,EJ91},
the formulas can instead be evaluated only on I-vertices, with
$EX\,AX$ in place of $\Pre$. We make the conventions for this
version explicit. Assume that the arena is bipartite by ownership,
so that every move alternates between $V_{\mathrm I}$ and
$V_{\mathrm{II}}$, and regard
\[
             s\in V_{\mathrm I}\longrightarrow
             t\in V_{\mathrm{II}}\longrightarrow
             u\in V_{\mathrm I}
\]
as one round. I chooses $t$, and II chooses $u$. For
$X\subseteq V_{\mathrm I}$, define the round predecessor by
\[
 s\in\operatorname{Pre}^{\circ}_{\mathrm I}X
 \quad\Longleftrightarrow\quad
 \exists t\;\bigl((s,t)\in E\ \wedge\
              \forall u\,((t,u)\in E\Rightarrow u\in X)\bigr),
 \qquad s\in V_{\mathrm I}.
\]
Thus, on I-vertices,
\[
       \operatorname{Pre}^{\circ}_{\mathrm I}X
                   =EX\,AX\,X=\Diamond\Box X.
\]
It advances one complete round; in terms of the original
one-edge predecessor,
\[
       \operatorname{Pre}^{\circ}_{\mathrm I}X
                =V_{\mathrm I}\cap\Pre(\Pre X).
\]

In this version, all fixed-point variables range over subsets of
$V_{\mathrm I}$, with top element $V_{\mathrm I}$. The sets
$D,H,R_i,G_i$ are also subsets of $V_{\mathrm I}$, and their
tests are made at these round boundaries. In particular, $D$
specifies the allowed I-positions; intermediate II-vertices are
part of a round. In the stopping convention of Section~\ref{sec:prelim},
the corresponding full-arena domain is $D\cup V_{\mathrm{II}}$.
The restriction of fixed-point variables to I-vertices can also
be expressed in the ordinary modal $\mu$-calculus by guarding
their bodies with $\mathsf I$.

Write $\Win^{\circ}$ and $\Phase^{\circ}$ for the resulting
formulas. Equations~\eqref{eq:base}--\eqref{eq:inner} become
\begin{equation}\label{eq:or-state-formulas}
\begin{aligned}
 \Win^{\circ}_\varnothing(D,H)
   &=\mu X.\;D\wedge(H\vee EX\,AX\,X),\\
 \Win^{\circ}_J(D,H)
   &=\mu Y.\;D\wedge
       \left(H\vee\bigvee_{i\in J}
                     EX\,AX\,\Phase^{\circ}_{J,i}(D,H,Y)\right),\\
 \Phase^{\circ}_{J,i}(D,H,Y)
   &=\nu Z.\;D\wedge\bigl[H\vee
       \bigl((\neg R_i\vee Y)\wedge EX\,AX\,Z\\
   &\hspace{35mm}\wedge
              \Win^{\circ}_{J\setminus\{i\}}(Z,H\vee G_i)
       \bigr)\bigr].
\end{aligned}
\end{equation}
Under these conventions,
\begin{equation}\label{eq:or-state-equivalence}
 \Win^{\circ}_J(D,H)
       =V_{\mathrm I}\cap\Win_J(D\cup V_{\mathrm{II}},H).
\end{equation}
Indeed, grouping moves into rounds preserves the colored
I-positions, all target visits, and all domain exits. The strategy
proof below applies with a complete round in place of one edge;
the predecessor for the opposing player becomes $AX\,EX$.
In particular, the $EX\,AX\,Z$ conjunct makes a complete round
before a GREEN phase restarts. Consequently, the winning
I-positions of the original unstopped game are
\[
       W_{\mathrm I}\cap V_{\mathrm I}
              =\Win^{\circ}_{\{1,\ldots,k\}}(V_{\mathrm I},\varnothing).
\]
This specialization uses colors and stopping tests on OR-states,
as in the automaton diagram. For the general arena of
Section~\ref{sec:prelim}, merely restricting the output to
$V_{\mathrm I}$ would not justify omitting colors or stopping
events at intermediate II-vertices.

\subsection{The restricted-diagram construction}

Lemma~4.2 of \cite{EJ99} writes the modified pairs condition as
an outer least fixed point. In its notation, with \(H\) replacing
the original stopping proposition \(R\),
\[
 \tau(Y)=H\vee\bigvee_{i\in J}AX_s A(g_i\ U_w\ H),
\]
where
\[
 g_i=A(\Phi_{J\setminus\{i\}}\vee F(H\vee G_i))
          \wedge(\neg R_i\vee Y)\wedge AX_s\mathit{true}.
\]
The pseudo-model calculation of next time in Observation~4.6
is the controllable predecessor. On the OR--AND--OR diagram
of~\cite{EJ99}, it is \(EX_s AX_s\), evaluated on OR states,
as in Section~\ref{sec:or-state-form}; the general one-edge
presentation uses \(\Pre\). Lemma~4.7
calculates weak until by a descending fixed point, evaluating
the lower-pair condition in the diagram restricted to its
current approximation \(Z\). This becomes the \(\nu Z\)
and the argument \(Z\) in \eqref{eq:inner}. The strong-next
requirements become \(\Pre Z\). Lemma~4.4 gives the base
\eqref{eq:base}. Thus \eqref{eq:base}--\eqref{eq:inner}
make the paper's restriction operation explicit within modal
fixed-point syntax.

\subsection{Proof of the winning-region theorem}

We prove Theorem~\ref{thm:main} by induction on \(|J|\),
simultaneously for all domains and targets. At \(J=\varnothing\),
least-fixed-point entry ranks give constrained reachability;
outside that region, II can avoid the target or force a domain
exit. Assume the result for fewer pairs, and write
\(W=\Win_J(D,H)\).

\subsubsection*{Player I's strategy}

Let \(Y^0=\varnothing\) and let \(Y^{a+1}\) be the outer
operator applied to \(Y^a\). A state first entering at stage
\(a+1\) either already lies in \(D\cap H\), or permits
choosing an index \(i\) and making one move into
\(Z=\Phase_{J,i}(D,H,Y^a)\). This works also at a II vertex,
where the predecessor condition requires every successor to
belong to that selected phase.

If \(H\) is encountered, win immediately. If \(Y^a\) is
encountered, restart with its smaller outer entry rank. Otherwise,
all phase nodes satisfy \(\neg R_i\). From each such node the
lower formula
\[
 \Win_{J\setminus\{i\}}(Z,H\vee G_i)
\]
supplies a strategy which stays in \(Z\) until it reaches
\(H\vee G_i\), or runs forever satisfying a remaining pair.
On reaching \(G_i\) without \(H\) or an outer restart, use
\(\Pre Z\) to make one actual move in \(Z\), then start
another lower phase.

Outer entry ranks can decrease only finitely often. In a final
infinite phase, either a lower strategy runs forever and wins
a remaining pair, or there are infinitely many GREEN stops
separated by actual moves. In the latter case, \(G_i\) occurs
infinitely and \(R_i\) never occurs during the final phase.
Thus I wins. This proves soundness without assuming determinacy
at the current number of pairs.

\subsubsection*{Useful identities at the outer fixed point}

For each \(i\in J\),
\begin{equation}\label{eq:phase-equality}
                \Phase_{J,i}(D,H,W)=W.
\end{equation}
First, a state in the left-hand side is either in \(D\cap H\),
or lies in \(D\) and can take a predecessor step into that same
phase. In either case the outer fixed-point equation places it
in \(W\). Also \(\Phase_{J,i}(D,H,Y^a)\subseteq W\),
by monotonicity. Consequently the I strategy just constructed
stays in \(W\) until a successful stop.

From any state of \(W\), this same strategy wins the lower
objective with domain \(W\) and target \(H\vee G_i\):
if that target is never reached, pair \(i\) cannot witness
the Rabin condition, so a remaining pair must witness it.
The induction hypothesis therefore gives
\begin{equation}\label{eq:lower-containing-W}
 W\subseteq\Win_{J\setminus\{i\}}(W,H\vee G_i).
\end{equation}
At non-target states the strategy can also make a next move
in \(W\). Since \(\neg R_i\vee W\) holds on \(W\),
these facts make \(W\) a postfixpoint of the inner greatest
fixed-point operator. This proves the other containment in
\eqref{eq:phase-equality}.

The outer equation now implies
\begin{equation}\label{eq:trap}
                  W=D\cap(H\cup\Pre W).
\end{equation}
In particular, outside \(W\), II can keep every nonterminal
continuation outside \(W\). No successful target in \(D\cap H\)
can be reached during that continuation.

\subsubsection*{Player II's strategy}

II challenges the indices in a fixed cyclic order. For the current
index \(i\), consider the descending approximants \(Z^0=V\),
\(Z^{a+1}=\Theta_i(Z^a)\) of the inner operator
\[
 \Theta_i(Z)=D\cap\left[H\cup
   \left((\neg R_i\cup W)\cap\Pre Z
       \cap\Win_{J\setminus\{i\}}(Z,H\cup G_i)\right)\right].
\]
Their intersection is \(W\) by \eqref{eq:phase-equality}.
Every state outside \(W\) therefore has a finite deletion
rank, the first approximation at which it is absent.

Suppose the current state belongs to \(Z^a\setminus Z^{a+1}\).
If it is outside \(D\), II has already won. Otherwise it is
outside \(H\), and at least one of the following holds:
\begin{enumerate}
\item It is in \(R_i\), completing the current challenge.
\item It is outside \(\Pre Z^a\). II can ensure a move outside
      \(Z^a\), strictly lowering the deletion rank.
\item It is outside
      \(\Win_{J\setminus\{i\}}(Z^a,H\cup G_i)\).
      Use the lower opponent strategy given by induction.
\end{enumerate}
In the third case, an exit from \(Z^a\) again lowers the rank.
If the lower strategy runs forever within \(Z^a\), it avoids
\(H\cup G_i\) and defeats every remaining Rabin pair. That
infinite continuation defeats all of \(\Phi_J\), since pair
\(i\) also fails by eventual absence of GREEN.

These actions preserve the complement of \(W\). For the lower
strategy, this follows from \eqref{eq:lower-containing-W} and
monotonicity in the domain: every state of \(W\) is winning
for the lower game with domain \(Z^a\supseteq W\). Before a
stop, the opponent strategy stays outside that lower winning
region. Rabin conditions are unchanged by deleting finite
prefixes, which justifies this usual winning-region property.

Deletion ranks cannot decrease infinitely during one challenge.
Thus either a lower strategy wins forever, or \(R_i\) is
reached. On completing a challenge, use \eqref{eq:trap} to make
one actual move outside \(W\), then challenge the next index.
The intervening move prevents infinitely many challenges from
being completed without time advancing. If all challenges continue
to complete, every \(R_i\) is visited infinitely, so every
Rabin pair fails. Domain exits also win for II. This completes
the induction and the proof.

\section{Size, Streett duality, and nonemptiness}\label{sec:finite-complexity}

Each recursive path removes distinct indices. Hence the expansion
is organized by ordered lists of distinct indices and has
factorial rather than polynomial size. With \(\Pre\) treated
as a primitive unary operation, a bound is
\(O(\operatorname{poly}(k)k!)\). Targets accumulate at most
\(k\) GREEN predicates, while the recursive domain is always
an atomic bound variable \(Z\), so there is no additional
uncontrolled substitution cost.

For literal scalar modal syntax, expanding \eqref{eq:pre}
duplicates its argument. In particular, the outer predecessor
duplicates the phase expression. A safe full bound is
\[
 O(\operatorname{poly}(k)\,2^k k!)
                  =2^{O(k\log(k+1))}.
\]
On the paper's OR-state presentation, \(\Pre=EX_s AX_s\)
uses its operand once, so the factorial bound applies directly.
The fixed-point nesting depth is at most \(2k+1\), with
alternating \(\mu,\nu,\mu,\ldots,\mu\) on a deepest branch.
Direct nested iteration therefore gives a running-time bound
\((|\mathcal A|k)^{O(k)}\), consistent with the paper's
nonemptiness algorithm and NP-completeness result.

For one pair, the recursion specializes to
\[
 \mu Y.\;\Pre\!\left(
 \nu Z.\;\left[(\neg R_1\vee Y)\wedge\Pre Z\wedge
       \mu X.\bigl(Z\wedge(G_1\vee\Pre X)\bigr)\right]
 \right).
\]
For two pairs, the outer disjunction has two branches: the first
uses the one-pair solver for pair~2 inside the pair~1 phase, with
target \(G_1\); the second exchanges the indices. This allows
different continuations to obtain their winning witness from
different pairs.

It is insufficient to take the disjunction of the separate
one-pair winning regions. For example, suppose II repeatedly
chooses to visit a \(G_1\)-vertex or a \(G_2\)-vertex and
returns to the choice point, and both RED sets are empty.
Every infinite play visits at least one GREEN set infinitely,
so I wins the Rabin disjunction. II can nevertheless avoid
either particular GREEN set forever, so I wins neither
individual pair from the choice point.

Finally, negate the fully expanded formula, exchange
\(\mu\) with \(\nu\), \(\wedge\) with \(\vee\), and
\(\Diamond\) with \(\Box\). The predecessor becomes
\(\operatorname{Pre}_{\mathrm {II}}\). The resulting dual
denotes II's winning states for the complementary Streett
condition, with the same size bound. The direct opponent
construction above justifies that game interpretation.

\subsection{Streett winning states and the nonemptiness bound}

Use $\Win_J^{\mathrm I}$ for the preceding formula, and let
$\Win_J^{\mathrm {II}}$ be the same expression with the two players
interchanged. With the domain-first convention, define
\begin{equation}\label{eq:streett-stopped}
 \mathcal S_J^P(D,H)=
 \neg\Win_J^{P^*}\bigl(\neg(D\cap H),\neg D\bigr).
\end{equation}
Here $P^*$ is the other player and complements are taken in the
arena. The transformed opponent game wins immediately outside $D$,
loses on $D\cap H$, and continues on $D\setminus H$. Thus the
direct determinacy proof gives the following consequence.

\begin{corollary}\label{cor:streett}
The formula $\mathcal S_J^P(D,H)$ defines $P$'s winning region
for the stopped Streett condition~\cite{Streett81}
\[
 \bigwedge_{i\in J}(\Inf(G_i)\Rightarrow\Inf(R_i)).
\]
In particular,
\[
 W_{\mathrm I}^{\mathrm{Streett}}
       =V\setminus\Win_J^{\mathrm {II}}(V,\varnothing).
\]
Negation normal form has the same asymptotic size and alternation
bound as the Rabin formula.
\end{corollary}

The exchange of players is necessary: the complement of I's
Rabin winning region is II's Streett winning region. Determinacy
is furnished by the strategy proof above, not assumed in applying
\eqref{eq:streett-stopped}. The construction concerns winning
regions; it does not assert that Streett strategies are positional.
The positionality result for the Rabin player in~\cite{EJ99} is
separate from the phase strategy used in our proof.
Appendix~\ref{app:ramsey} explains its interpretation as a
homogeneous-subtree theorem and contrasts it with the two-sided
positional conclusion for parity games.

For completeness, let $N$ be the number of arena vertices, $E$
the number of edges, and $L$ the expanded formula size. Direct
nested fixed-point evaluation has the safe bound
\begin{equation}\label{eq:runtime}
 O\bigl(L(N+E)(N+1)^{2k+1}\bigr).
\end{equation}
For a binary tree automaton, nonemptiness allows input labels to
be chosen with transitions, giving a one-letter AND/OR diagram.
After duplicate transitions are merged, this diagram has size
polynomial in the number $m$ of automaton states, at most cubic
for binary branching. I chooses transitions and II chooses a
branch. The initial automaton state satisfies the Rabin or Streett
winning formula exactly when the corresponding automaton is
nonempty. For $k\ge1$, \eqref{eq:runtime} consequently gives
$(mk)^{O(k)}$ for both conditions.

This is the bound of Theorem~4.1 and Corollary~5.8 of~\cite{EJ99}.
The original Streett argument uses a dual automaton and invokes
Borel determinacy in Lemma~5.6. Here the direct Rabin strategy
proof supplies the determinacy needed for the Boolean dual.
Missing transitions can be completed with rejecting sinks before
the game is formed; this does not change the asymptotic bound.

\newtheorem{example}[theorem]{Example}
\newcommand{\cl}{\operatorname{cl}}
\newcommand{\Int}{\operatorname{int}}
\newcommand{\pow}{\mathcal{P}}
\newcommand{\R}{\mathbb{R}}
\newcommand{\Q}{\mathbb{Q}}
\newcommand{\Dtwo}{\boldsymbol{\Delta}^0_2}
\newcommand{\gap}{\operatorname{gap}}

\section{Least and Greatest Fixpoints as a Coarse Boundary}
\label{sec:boundary}

Let $X$ be a set and let $\Gamma\colon\pow(X)\to\pow(X)$ be monotone, that is,
$S\subseteq T$ implies $\Gamma(S)\subseteq\Gamma(T)$. By the Knaster--Tarski
theorem, $\Gamma$ has a least fixpoint, denoted by $\mu$,  and a greatest fixpoint denoted by $\nu$.

\begin{definition}
The \emph{gap} of $\Gamma$ is $\gap(\Gamma)=\nu\setminus\mu$.
\end{definition}

This splits $X$ into three regions: $\mu$ (definitely in),
$X\setminus\nu$ (definitely out), and $\gap(\Gamma)$ (undetermined).

\begin{proposition}\label{prop:gap}
A point $x$ lies in $\gap(\Gamma)$ if and only if there are fixpoints $P,Q$ of
$\Gamma$ with $x\in P$ and $x\notin Q$.
\end{proposition}

\begin{proof}
If $x\in\nu\setminus\mu$, take $P=\nu$ and $Q=\mu$. Conversely, every fixpoint
lies between $\mu$ and $\nu$, so $x\in P\subseteq\nu$, and $x\notin Q$ with
$\mu\subseteq Q$ gives $x\notin\mu$.
\end{proof}

\subsection{Comparison with the topological boundary}

For a subset $B$ of a topological space,
$\partial B=\cl(B)\setminus\Int(B)=\cl(B)\cap\cl(X\setminus B)$.
The two situations run in parallel:
\[
  \Int(B)\subseteq B\subseteq\cl(B),
  \qquad\qquad
  \mu\subseteq P\subseteq\nu \quad\text{for every fixpoint } P.
\]

\begin{center}
\renewcommand{\arraystretch}{1.25}
\begin{tabular}{p{0.2\textwidth}p{0.34\textwidth}p{0.34\textwidth}}
\hline
 & \textbf{Topological boundary} & \textbf{Fixpoint gap}\\
\hline
Inner set & $\Int(B)$ & $\mu$\\
Outer set & $\cl(B)$ & $\nu$\\
Undetermined part & $\cl(B)\setminus\Int(B)$ & $\nu\setminus\mu$\\
Depends on & the set $B$ & the operator $\Gamma$ only\\
Structure needed & a topology & a monotone operator\\
Closed? & always & not in general\\
\hline
\end{tabular}
\end{center}

The gap is coarse in the following senses.
\begin{enumerate}
  \item All fixpoints of $\Gamma$ share the same gap.
  \item A set $S$ with $\mu\subseteq S\subseteq\nu$ need not be a fixpoint.
  \item The gap can be all of $X$, as when $\Gamma(S)=S$.
  \item Points outside the gap receive an ordinal rank: the stage at which they
        enter $\mu$ when iterating up from $\emptyset$, or leave $\nu$ when
        iterating down from $X$. Points in the gap receive none.
\end{enumerate}

\begin{remark}
Closure and interior are themselves fixpoints, but with the roles reversed:
$\cl(B)$ is the \emph{least} fixpoint of $S\mapsto B\cup\cl(S)$, and $\Int(B)$
is the \emph{greatest} fixpoint of $S\mapsto B\cap\Int(S)$. These come from two
different operators, so $\partial B$ is not the gap of either one. The
comparison above is an analogy, not an identity.
\end{remark}

\subsubsection{Example: temporal logic}

\begin{example}
Let $X$ be the state set of a transition system, let $p,q\subseteq X$, and let
$\Diamond S$ be the set of states with a successor in $S$. Put
\[
  \Gamma(S)=p\cup(q\cap\Diamond S).
\]
Then $\mu$ is the set of states from which some path satisfies ``$q$ until
$p$'', while $\nu$ also admits paths on which $q$ holds forever. Hence
$\gap(\Gamma)$ is the set of states that have an infinite $q$-path but no
$q$-path reaching $p$.
\end{example}

\subsubsection{Example: the Hausdorff derivative}

Let $X$ be a Polish space and $A\subseteq X$. On the complete lattice of closed
subsets of $X$, define
\[
  D(F)=\cl(A\cap F)\cap\cl(F\setminus A).
\]
This is monotone and satisfies $D(F)\subseteq F$. Its least fixpoint is
$\emptyset$, so its gap equals its greatest fixpoint $\nu$. Iterate from the
top:
\[
  F_0=X,\qquad F_{\eta+1}=D(F_\eta),\qquad
  F_\lambda=\bigcap_{\eta<\lambda}F_\eta\quad(\lambda\text{ limit}).
\]
Since $X$ is second countable, this decreasing sequence of closed sets
stabilizes at a countable stage, and its final value is $\nu$. A closed set $F$
satisfies $D(F)=F$ exactly when $A\cap F$ and $F\setminus A$ are both dense in
$F$, so $\nu$ is the largest closed set with this property.

\begin{theorem}\label{thm:gap}
Let $X$ be Polish. Then $A\in\Dtwo(X)$ if and only if $\nu=\emptyset$, that is,
if and only if the gap of $D$ vanishes.
\end{theorem}

\begin{proof}
Suppose $A\in\Dtwo(X)$ and $\nu\neq\emptyset$. Then $A\cap\nu$ and
$\nu\setminus A$ are disjoint, dense, and $G_\delta$ in the Polish space $\nu$,
contradicting the Baire category theorem.

Conversely, suppose $\nu=\emptyset$, so $F_\alpha=\emptyset$ for some countable
$\alpha$. Put $H_\eta=\cl(F_\eta\setminus A)$, so that
$F_\eta\supseteq H_\eta\supseteq F_{\eta+1}$. A point of $F_\eta$ outside $A$
lies in $H_\eta$, so $F_\eta\setminus H_\eta\subseteq A$. A point of
$A\cap H_\eta$ lies in both $\cl(A\cap F_\eta)$ and $\cl(F_\eta\setminus A)$,
hence in $F_{\eta+1}$, so $H_\eta\setminus F_{\eta+1}$ is disjoint from $A$.
Every point of $X$ lies in $F_\eta\setminus F_{\eta+1}$ for a unique
$\eta<\alpha$. Therefore
\[
  A=\bigcup_{\eta<\alpha}(F_\eta\setminus H_\eta),
  \qquad
  X\setminus A=\bigcup_{\eta<\alpha}(H_\eta\setminus F_{\eta+1}).
\]
Each difference of closed sets is $F_\sigma$, so $A$ and $X\setminus A$ are both
$F_\sigma$, and $A\in\Dtwo(X)$.
\end{proof}

When the gap vanishes, every point has a rank, namely the unique $\eta$ with
$x\in F_\eta\setminus F_{\eta+1}$. These ranks yield the representation of $A$
as a countable transfinite difference of open sets.

\begin{example}
For $A=\Q\subseteq\R$ we have $D(\R)=\cl(\Q)\cap\cl(\R\setminus\Q)=\R$, so
$\nu=\R$ and the gap is the whole line. Accordingly, $\Q\notin\Dtwo(\R)$.
\end{example}

\section{Countable Transfinite Difference representations of \(\Delta^0_3\) payoffs}
\label{sec:difference}

Let \(T\subseteq M^{<\omega}\) be a nonempty prefix-closed tree over a
set \(M\), with no terminal nodes.
A child is an immediate one-move extension.
Each node has a designated owner; alternating ownership by length
is a special case.
Its branches form the space
\[
  [T]=\{x\in M^\omega: x\upharp n\in T\text{ for every }n<\omega\}.
\]
For \(s\in T\), write
\[
  [T]_s=\{x\in[T]:s\preceq x\}.
\]
These cylinders generate the topology on \([T]\).
An open set is a union of sets determined by finite
prefixes, and an $F_\sigma$ set is a countable union of closed
sets.

In the following we consider $T\subseteq\omega^{<\omega}$.
All arguments are in ordinary set theory with choice.
Here the Borel classes are understood in the noneffective sense;
effective syntax is considered in Section~\ref{sec:bradfield}.

Payoffs are subsets of $[T]$. A subgame starting at $s$ retains
that prefix when its eventual branch is tested against the payoff.
Stopping tests begin at $s$, not at an earlier ancestor. Thus
history-dependent conditions are represented without assuming
that they depend only on a last graph vertex.

Finite Rabin and Streett conditions are $\Delta^0_3$ payoffs.
Indeed, for a vertex predicate $C$,
\[
 \Inf(C)=\bigcap_N\bigcup_{n\ge N}
          \{x:x\mathbin{\upharpoonright}n\in C\}\in\Pi^0_2,
 \qquad \Fin(C)\in\Sigma^0_2 = F_\sigma.
\]
A finite Boolean combination of these predicates belongs to
$\Delta^0_3$. This assertion classifies individual plays; it
does not classify an automaton's language of input trees, whose
definition also quantifies over runs and branches.

The Hausdorff-Kuratowski theorem says that, in  a Polish space $X$ such as $[T]$,
the $\Delta^0_3$ sets are exactly the countable transfinite differences of $F_\sigma$ sets; we formalize this now.
For an ordinal $\eta=\lambda+n$, where $\lambda=0$ or a limit and
$n<\omega$, put $\parity(\eta)=n\bmod2$.

\begin{definition}[Difference payoff]\label{def:difference}
Given an increasing family $(U_\gamma)_{\gamma<\alpha}$ of
$F_\sigma$ subsets of $[T]$, define
\begin{equation}\label{eq:difference}
 A_\eta=D_\eta(\vec U)=
 \bigcup_{\substack{\gamma<\eta\\
       \parity(\gamma)\ne\parity(\eta)}}
 \left(U_\gamma\setminus\bigcup_{\delta<\gamma}U_\delta\right),
 \qquad \eta\le\alpha.
\end{equation}
\end{definition}
In other words, the set $D_\eta$ consists of those $x$ for which the least $\gamma$ with $x \in U_\gamma$
has parity opposite to $\eta$.
Note, $A_0=\varnothing$.
By the
Hausdorff--Kuratowski theorem~\cite{Kechris95},
\begin{equation}\label{eq:HK}
 \Delta^0_3([T])
   =\bigcup_{\alpha<\omega_1}D_\alpha(\Sigma^0_2([T])).
\end{equation}
Here $\omega_1$ is the first uncountable ordinal, and 
\[ D_\alpha(\Sigma^0_2([T])) \;=\; \{D_\alpha((U_\gamma))\:: (U_\gamma)_{\gamma < \alpha} \text{\ increasing, and all \ } F_\sigma\}
\].
This normal-form
theorem is used as a descriptive-set-theoretic result, not as a
determinacy principle. The easy left implication in
\eqref{eq:HK} follows because both the selected layers  (i.e. differing parity) and the
opposite layers (same parity) are countable unions of intersections of
$\Sigma^0_2$ and $\Pi^0_2$ sets; the complement also includes
the $\Pi^0_2$ set outside $\bigcup_\gamma U_\gamma$.

\begin{lemma}[Recursion and local agreement]\label{lem:agreement}
For a fixed increasing difference code,
\begin{equation}\label{eq:payoff-successor}
                 A_{\beta+1}=U_\beta\setminus A_\beta.
\end{equation}
At a nonzero countable limit $\lambda$, choose positive even
ordinals $\beta_n<\lambda$ increasing cofinally. Then
\begin{equation}\label{eq:payoff-limit}
 A_\lambda=\bigcup_n A_{\beta_n},\qquad
 A_{\beta_n}\subseteq A_{\beta_{n+1}}.
\end{equation}
Furthermore,
\begin{equation}\label{eq:local-agreement}
 A_\lambda\cap U_\gamma=A_{\beta_n}\cap U_\gamma
                         \quad\text{if }\gamma<\beta_n.
\end{equation}
\end{lemma}

\begin{proof}
Successive parities are opposite. Inside $U_\beta$, the next
difference therefore selects exactly the layers omitted by
$A_\beta$. At a limit, both $\lambda$ and each $\beta_n$ are
even; all select odd entry layers, up to the corresponding
endpoint. Cofinality gives \eqref{eq:payoff-limit}. A branch in
$U_\gamma$ has its first entry at or before $\gamma$, so both
payoffs in \eqref{eq:local-agreement} inspect the same entry
layer and agree on it.
\end{proof}

Write
\begin{equation}\label{eq:closed-code}
                 U_\gamma=\bigcup_{e<\omega}[K_{\gamma,e}],
\end{equation}
where the $K_{\gamma,e}\subseteq T$ are prefix closed. Such a
tree need not be pruned: once a play exits it, no extension can
reenter it. This permanence is the basis of the switching
arguments below.

\section{Positive formulas at countable difference ranks}
\label{sec:transfinite}

Use the same domain-first stopping convention as in
Section~\ref{sec:prelim}. Let $F^P_\alpha(D,H)$ be the formula
for player $P$ and infinite payoff $A_\alpha$, and let
$B^P_\alpha(D,H)$ be its complementary-payoff version. Define
the latter by syntactic duality:
\begin{equation}\label{eq:trans-dual}
 B^P_\alpha(D,H)=
 \neg F^{P^*}_\alpha\bigl(\neg(D\cap H),\neg D\bigr).
\end{equation}
The right-hand side is converted to negation normal form. The
opponent's successful stopping set is the original domain
complement, its losing stop is $D\cap H$, and its continuation
region is $D\setminus H$. Thus \eqref{eq:trans-dual} has the
required stopped-game interpretation whenever the lower game
has been proved determined. Both parameters occur positively
after negations are pushed inward.

For either player define
\[
 M_P(D,H,Y)=D\cap\bigl(H\cup\operatorname{Pre}_P Y\bigr).
\]
The formulas are
\begin{align}
 F^P_0(D,H)
   &=\mu X.\;D\cap(H\cup\operatorname{Pre}_P X),
       \label{eq:trans-base}\\
 F^P_{\beta+1}(D,H)
   &=\mu Y.\;\Bigl[M_P(D,H,Y)\notag\\
   &\hspace{20mm}{}\cup\bigcup_e
          B^P_\beta\bigl(D\cap(K_{\beta,e}\cup H\cup Y),
                              H\cup Y\bigr)\Bigr],
       \label{eq:trans-successor}\\
 F^P_\lambda(D,H)
   &=\mu Y.\;\Bigl[M_P(D,H,Y)\cup\bigcup_n
                       F^P_{\beta_n}(D,H\cup Y)\Bigr].
       \label{eq:trans-limit}
\end{align}
Countable unions here denote countable disjunctions of formulas.
Every lower call is expanded with fresh bound variables. Its
difference ordinal is strictly smaller, so the expanded syntax
tree is countable and well founded. All fixed-point variables
and stopping parameters are syntactically positive. In
particular, no inner expression is an oracle for a game at the
ordinal currently being constructed.

The successor domain includes $H\cup Y$, even outside the
selected closed tree. Reaching a winning stop must remain a win
on the same move that exits $K_{\beta,e}$. The term $M_P$ is
also needed for arbitrary global stops. If all closed trees are
empty, the original game can still be won by reaching $H$;
without the predecessor term the successor construction would
miss this possibility. At a limit the term is redundant given
correct lower stopped solvers, but it makes the common trap
argument explicit.

\begin{theorem}[Countable stopped-game formulas]\label{thm:transfinite}
For every countable difference code, every $D,H\subseteq T$,
and either designated player $P$, the formula
$F^P_\alpha(D,H)$ defines the winning region for the stopped
payoff $A_\alpha$. The formula $B^P_\alpha(D,H)$ defines the
winning region for its complementary infinite payoff, with
the same stopping convention. The proof constructs strategies
for both players on the original tree.
\end{theorem}

\begin{proof}
Induct on $\alpha$, simultaneously for all codes, starting
histories, stopping parameters, and assignments of the designated
player. At zero the infinite payoff is empty, and
\eqref{eq:trans-base} is constrained reachability. Its dual is
\[
 B^P_0(D,H)=\nu X.\;D\cap(H\cup\operatorname{Pre}_P X),
\]
the safety-or-successful-stop formula. Entry ranks and the
greatest-fixed-point invariant give both strategies.

\smallskip\noindent
\emph{Successor: the designated player's strategy.}
Let $W$ be the least fixed point in \eqref{eq:trans-successor}.
At a node first entering at stage $\xi+1$, either it belongs
to $D\cap H$, or the predecessor term permits one move into
$W^\xi$, or some component $e$ supplies a lower winning
strategy with complementary payoff $A_\beta^c$, domain
\[
 E_e^\xi=D\cap(K_{\beta,e}\cup H\cup W^\xi),
\]
and target $H\cup W^\xi$. On reaching $H$, the original game
is won. On reaching $W^\xi$ without such a stop, restart at a
smaller entry rank. Predecessor moves likewise lower that rank.
There cannot be infinitely many such steps or restarts. A final
infinite lower phase stays in $D\cap K_{\beta,e}$ and
satisfies $A_\beta^c$. Prefix closure of $K_{\beta,e}$ shows
that the whole branch belongs to $[K_{\beta,e}]$, even if the
phase begins after a nonempty prefix. It therefore belongs to
$U_\beta\setminus A_\beta=A_{\beta+1}$.

\smallskip\noindent
\emph{Successor: the opponent's strategy.}
We have $W\subseteq D$, $D\cap H\subseteq W$, and
$M_P(D,H,W)\subseteq W$. At a nonterminal node outside $W$,
the opponent can therefore keep the next node outside $W$.
For every component $e$, such a node is outside the winning
region of the corresponding lower game, so the induction
hypothesis supplies a lower opponent strategy.

Choose the least $e$ with the current node in $K_{\beta,e}$,
and follow that strategy with the fixed parameters $W$.
It cannot reach $H\cup W$ inside its domain, because that
would win for $P$. If it exits $D$, the original game is lost
by $P$. Otherwise an exit from the lower domain is an exit
from $K_{\beta,e}$, still outside $W$, and the opponent
restarts with the least remaining live component. Each exit
is permanent. Infinitely many switches exit all constituents
of $U_\beta$. A final infinite phase satisfies $A_\beta$
and hence avoids $U_\beta\setminus A_\beta$. If no piece
remains, the strategy keeping play outside $W$ avoids the
original successful stop, and every infinite continuation is
already outside $U_\beta$. Thus the opponent wins outside $W$.

\smallskip\noindent
\emph{Limit: the designated player's strategy.}
For \eqref{eq:trans-limit}, least-fixed-point entry ranks again
permit only finitely many predecessor steps and restarts.
Unless an original successful stop occurs, a final lower phase
satisfies some $A_{\beta_n}\subseteq A_\lambda$. This gives
the designated player's strategy from the least fixed point.

\smallskip\noindent
\emph{Limit: closed pieces and the opponent's strategy.}
Enumerate the closed constituents of all $U_\gamma$,
$\gamma<\lambda$, as $C_e=[K_e]$, retaining an index
$\gamma_e$ with $C_e\subseteq U_{\gamma_e}$. Choose $n(e)$
so that $\gamma_e<\beta_{n(e)}$. Lemma~\ref{lem:agreement}
gives
\begin{equation}\label{eq:cover-agreement}
 A_\lambda\subseteq\bigcup_e C_e,
 \qquad A_\lambda\cap C_e=A_{\beta_{n(e)}}\cap C_e.
\end{equation}
Let $W$ be the outer least fixed point. Outside $W$, for every
$n$, the lower opponent strategy avoids the successful target
$H\cup W$ as long as it remains in $D$, and either exits
$D$ or avoids $A_{\beta_n}$ on an infinite continuation.

At a nonterminal current node, choose the least live $K_e$ and
use the strategy for $\beta_{n(e)}$ until an original stop or
an exit from $K_e$. Such an exit still lies outside $W$;
switch to the least remaining live piece. Infinitely many
switches exit the covering of $A_\lambda$. A final infinite
phase lies in $C_e$ and avoids $A_{\beta_{n(e)}}$, so it
avoids $A_\lambda$ by \eqref{eq:cover-agreement}. If no piece
remains, use the outside-$W$ trap supplied by $M_P$. Domain
exits win for the opponent, and an infinite continuation then
lies outside the covering. This proves its strategy outside $W$.

We have proved determination and the interpretation of $F$
without using a determinacy theorem at the current rank.
Applying the same result with $P^*$ and the transformed stops
in \eqref{eq:trans-dual} proves the stated interpretation of
$B$. This completes the simultaneous induction.
\end{proof}

\begin{corollary}\label{cor:delta3}
Every $\Delta^0_3$ payoff $A$ on a countable pruned game tree
is determined. For any countable difference representation
$A=A_\alpha$, its complementary winning regions are
\[
 W_P(A)=F^P_\alpha(T,\varnothing),\qquad
 W_{P^*}(A^c)=B^{P^*}_\alpha(T,\varnothing)
                         =T\setminus W_P(A).
\]
\end{corollary}

\begin{proof}
Use \eqref{eq:HK} and Theorem~\ref{thm:transfinite}.
\end{proof}

For example, the first limit is
\[
 F^P_\omega(D,H)=\mu Y.\;\left[
 D\cap(H\cup\operatorname{Pre}_P Y)
       \cup\bigcup_{n\ge1}F^P_{2n}(D,H\cup Y)\right].
\]
The lower terms depend on $Y$. Closed local agreement, rather
than an arbitrary union of winning sets, makes this limit
construction valid. The argument takes place on the original
history tree and uses neither a covering projection nor a
closed-set resolving construction.

\section{Infinitary syntax and Bradfield's characterization}
\label{sec:bradfield}

\subsection{Two meanings of formula}

The Rabin expression is a finite scalar modal $\mu$-calculus
formula over the original arena labels. The expression for an
arbitrary countable difference code instead uses countable
disjunctions and predicates for its closed trees. It is a
well-founded infinitary expression on the history tree. An
infinite arena is not replaced by a finite one, and an arbitrary
history predicate is not assumed to be a label of the original
finite graph. In particular, Corollary~\ref{cor:delta3} by
itself is not a finite model-checking algorithm.

For effective codes, the latter construction can be formalized
in infinitary $\mu$-arithmetic. Its basic set terms are
$\mu(x,X).\varphi$ and $\nu(x,X).\varphi$, with $X$ positive;
it also permits recursively presented countable conjunctions
and disjunctions whose formulas have a common finite set of
free variables. The formula occurrence tree must be well
founded. Atomic tests are recursive; finite arithmetic
predicates are expanded using ordinary number quantifiers.
There is no claim that validity of arbitrary syntax codes is
decidable.

\subsection{The effective upper bound}

Use $\Sigma^\mu_0=\Pi^\mu_0$ for first-order formulas with set
parameters. Successor levels close the previous $\Sigma$ and
$\Pi$ levels under positive first-order operations and least
fixed points, with greatest fixed points defining the dual
class. At a recursive limit, the $\Sigma$ level permits
recursive countable disjunctions of lower-level formulas; the
$\Pi$ level is dual.

For the following syntactic bound, effective difference codes
include ordinal notation data with effective successor/limit
decomposition, cofinal sequences, and the uniform closed-tree
predicates needed by the recursive calls. A recursive ordering
alone does not automatically supply a computable predecessor,
parity test, or fundamental sequence. Transformations operate
on the supplied valid codes and do not test their validity.

\begin{proposition}\label{prop:effective-bound}
For such an annotated effective difference code,
\[
 F^P_\alpha(D,H)\in\Sigma^\mu_{\alpha+1},\qquad
 B^P_\alpha(D,H)\in\Pi^\mu_{\alpha+1}.
\]
The free parameters remain positive.
\end{proposition}

\begin{proof}
The base is a least fixed point over a first-order body. At a
successor the lower complementary solver is
$\Pi^\mu_{\beta+1}$ and the new least fixed point gives
$\Sigma^\mu_{\beta+2}$. Here the index $e$ in
\eqref{eq:trans-successor} is an ordinary existential number
variable in one uniform formula; it occurs in the predicate
$K_{\beta,e}$. This first-order quantification is why that
choice adds no separate infinitary alternation level.
The substitutions for domains and targets are finite positive
Boolean expressions. At a limit, $\beta_n+1<\lambda$ for every
$n$, so the countable disjunction of lower formulas is at level
$\Sigma^\mu_\lambda$, and the outer least fixed point places
the result in $\Sigma^\mu_{\lambda+1}$. Duality gives the
other bound.
\end{proof}

This proposition is a bound in $\mu$-arithmetic with the stated
coding data. It does not silently treat an arbitrary countable
modal disjunction as a first-order operation, or equip an
unannotated formula with an effective rank certificate.

\subsection{Evaluation games give \(\Delta^0_3\) payoffs}

In an evaluation game, the verifier chooses a disjunct or an
existential witness, while the refuter chooses a conjunct or
a universal witness. A bound-variable occurrence returns to
its defining body. Terminal arithmetic atoms decide finite
plays. On an infinite play, the verifier wins if the outermost
infinitely regenerated binder is a greatest fixed point.

\begin{lemma}[Outermost recurrent binder]\label{lem:recurrent}
Every infinite nonterminal evaluation play of a well-founded
infinitary formula has a unique outermost infinitely
regenerated binder. Eventually the play remains in its syntax
subtree.
\end{lemma}

\begin{proof}
View a play as descent in the occurrence tree with returns from
variable occurrences to binding ancestors. A return may be
subdivided to visit the binder explicitly. If no binder were
regenerated infinitely, after the last returns to a node and
its ancestors the play would enter one child subtree
permanently. Repeating would produce an infinite syntax
branch, contrary to well-foundedness. Choose a recurrent
binder of minimum finite depth. Its finitely many strict
binder ancestors recur only finitely. After their last
returns and a later visit to this binder, the play cannot
leave its subtree. Every other recurrent binder is therefore
its descendant, proving uniqueness and eventual confinement.
\end{proof}

\begin{proposition}\label{prop:evaluation}
The evaluation game is adequate for the fixed-point semantics.
For a recursive well-founded infinitary formula closed in set
variables, its winning payoff is effective $\Delta^0_3$,
uniformly in the starting numerical parameters. With free set
parameters, the assertion relativizes to their combined oracle.
\end{proposition}

\begin{proof}
Semantic adequacy follows by induction on the well-founded
syntax tree, allowing valuations of free set variables. At a
least fixed point, a true element is assigned its entry rank.
The body strategy uses a lower approximant as the bound
variable's value, and a return through that variable decreases
the rank. Infinitely many such returns are impossible. At a
greatest fixed point, use its fixed-point valuation: infinitely
many returns win at that binder, and otherwise a final body
strategy wins. Boolean operations, number quantifiers, and
countable connectives have their usual game interpretations.
Falsity is treated dually. Lemma~\ref{lem:recurrent} gives
the prescribed outcome of every infinite play.

For a binder occurrence $b$, let
\[
 E_b=\Inf(b)\cap
     \bigcap_{a\text{ a strict binder ancestor of }b}\Fin(a).
\]
Each $E_b$ is uniformly $\Sigma^0_3$, since there are finitely
many ancestors. On infinite legal plays these sets partition
the space by Lemma~\ref{lem:recurrent}. The union for greatest
binders and the union for least binders are consequently
complementary $\Sigma^0_3$ sets on that space. Finite outcomes
and first illegal moves are open outcomes, and the space of
infinite legal nonterminal plays is closed. Both players'
full payoffs are therefore $\Sigma^0_3$, hence $\Delta^0_3$.
\end{proof}

Thus recursive well-founded infinitary formulas closed in set
variables define sets
that are winning-position sets for effective $\Delta^0_3$
games. No effective priority assignment is needed for this
aggregate upper bound.

\subsection{The established pointclass equalities}

For a payoff class $\Gamma$, let $\partial\Gamma$ be the
class of parameter sets on which player I wins a game with
payoff uniformly in $\Gamma$. Bradfield's finite theorem
and its transfinite extension identify this class exactly.
With the effective hierarchy conventions of~\cite{BDQ05},
their result is
\begin{equation}\label{eq:BDQ}
 \partial D_\alpha(\Sigma^0_2)=\Sigma^\mu_{\alpha+1}
                  \qquad(0<\alpha<\CK),
\end{equation}
and
\begin{equation}\label{eq:aggregate}
 \partial\Delta^0_3
           =\bigcup_{\alpha<\CK}\Sigma^\mu_\alpha.
\end{equation}
Here $\CK$ is the first nonrecursive ordinal, in distinction
to the boldface $\omega_1$ of \eqref{eq:HK}. The open-game
base is $\partial\Sigma^0_1=\Sigma^\mu_1$; our literal
$D_0=\varnothing$ is not that base. The aggregate equality
uses an effective Hausdorff normal-form theorem. We cite
these established equalities, rather than asserting a uniform
procedure that extracts enriched ordinal data from arbitrary
presentations of a $\Delta^0_3$ set.

The relation of the present construction to these results is
precise. Theorem~\ref{thm:transfinite} gives explicit stopped
solvers and both strategies for every countable difference
code. Proposition~\ref{prop:effective-bound} gives their
effective upper bound for the annotated presentations.
Proposition~\ref{prop:evaluation} explains the converse
connection between infinitary syntax and $\Delta^0_3$
evaluation payoffs. The full sharp conventional levelwise
classification is the theorem of~\cite{BDQ05}, not a new
claim of this paper.

Bradfield's 2003 generalized Wolfe proof already constructs
both players' strategies; fixed-point duality and direct
strategy extraction alone are therefore not distinctions
from that work. At the limit in the published 2005 proof,
the last sentence on p.~389 invokes Borel determinacy.
Our closed local agreement argument supplies the opponent
strategy at that step. The domain and stopping parameters
also make explicit the dependence of each lower game on
the current approximation. Appendix~\ref{app:limit-example}
illustrates why that dependence cannot be dropped.

\appendix
\section{A limit example requiring parameterized lower formulas}
\label{app:limit-example}

Consider the full alternating binary tree, and let
$y(n)=x(2n+1)$ record II's bits on a play $x$. I's bits do
not affect the payoff. Put
\[
 C_n=\{x:y=0^\omega\}\cup
          \{x:\exists j\le n\;y(j)=1\}.
\]
These sets are closed, increasing, and cover all plays.
Nevertheless, at every history in which II has played only
zeros, II can defeat any fixed $C_n$ by waiting beyond $n$
before playing its first one. Hence
\[
 S:=\bigcup_n W_{\mathrm I}(C_n)
     =\{s:\text{an earlier II move in }s\text{ was }1\}.
\]
We have $\Pre S=S$. Therefore
\begin{equation}\label{eq:bad-attractor}
 \mu Y.\left(\Pre Y\cup\bigcup_n W_{\mathrm I}(C_n)\right)
       =S\ne T,
\end{equation}
although I wins the union payoff from every position.

This example uses even truncations of one difference code:
take
\[
 U_0=\varnothing,\qquad U_{2n+1}=U_{2n+2}=C_n.
\]
Then $A_{2n+2}=C_n$ and $A_\omega=[T]$. The parameterized
solver succeeds. From any history containing only II-zeros,
either II remains at zero forever, satisfying $C_0$, or it
plays a one and reaches $S$. Thus the lower game with payoff
$C_0$ and successful stop $S$ is won from every position.

The published proof of~\cite[Theorem~3, p.~389]{BDQ05}
verbally introduces such stopped lower games, but its displayed
formula has the form in \eqref{eq:bad-attractor} if the
$\Phi_i$'s are read as the fixed earlier winning regions
previously defined there. Under that literal reading, the
display does not express the verbal recursion. The example
explains the retained parameter in \eqref{eq:trans-limit};
it does not refute the pointclass characterization.

\section{Ramsey characterizations of finite parity and Rabin games}
\label{app:ramsey}

Determinacy can be read as the existence of a subtree whose
branches all have the same winning outcome, subject to the
branching constraints imposed by the players. On a finite arena,
positionality strengthens this statement: the homogeneous subtree
is the unfolding of a subgraph of the original arena. We make
this interpretation precise for parity and Rabin conditions.
The results below are combinatorial reformulations of the
positional determinacy theorem of~\cite{EJ91} and the contained-model
theorem of~\cite{EJ99}. The term \emph{Ramsey characterization}
refers to this constrained homogeneity of branches.

\subsection{Strategy subtrees and finite prunings}

Fix a finite arena
$\mathcal A=(V_{\mathrm I}\sqcup V_{\mathrm{II}},E)$ with no
dead ends and a starting vertex $v$. Its unfolding $T_v$ consists
of all finite legal paths starting at $v$, ordered by extension.
A node is owned by the player who owns its last vertex. An
immediate child extends the path by one edge. The branches
$[T_v]$ are the infinite plays from $v$.

Let $B\subseteq[T_v]$ be I's payoff, and put
$B_{\mathrm I}=B$ and $B_{\mathrm{II}}=[T_v]\setminus B$.
A \emph{$P$-strategy subtree} is a prefix-closed subtree
$S\subseteq T_v$ containing the root and retaining exactly one
immediate child at every $P$-node and every immediate child at
every opponent node. It has no terminal nodes. It is
\emph{homogeneous for $P$} if $[S]\subseteq B_P$. Thus $P$ wins
from $v$ exactly when such a homogeneous strategy subtree exists.
The homogeneity concerns the outcome of a whole branch, rather
than the labels of individual vertices.

A \emph{positional pruning for $P$ from $v$} is a subgraph
$H=(U,F)$ of $\mathcal A$ such that $v\in U$, every vertex of
$U$ is reachable from $v$ in $H$, and
\[
 \begin{cases}
 \text{exactly one edge out of $u$ is retained},&u\in U\cap V_P,\\
 \text{every arena edge out of $u$ is retained},&u\in U\cap V_{P^*}.
 \end{cases}
\]
Here $P^*$ denotes the opponent. In particular, all successors of
an opponent vertex in $U$ belong to $U$. Such an $H$ has no dead
ends, and its unfolding is a $P$-strategy subtree whose choices
depend only on the current arena vertex. Conversely, every
positional strategy yields such a pruning after unreachable
vertices are discarded. Its finite representation has at most
$|V|$ vertices, with at most one copy of each arena vertex.

We will use the following elementary description of recurrence.
For an infinite path $\rho$ in a finite graph, write
\[
 \operatorname{Rec}(\rho)=
       \{u:u\text{ occurs infinitely often in }\rho\}.
\]
Call a nonempty vertex set $C$ \emph{cyclic and strongly connected}
if the induced graph $H[C]$ is strongly connected and contains a
directed cycle. A singleton qualifies only if it has a self-loop.

\begin{lemma}\label{lem:ramsey-recurrence}
Let $H$ be a finite rooted graph in which every vertex is reachable
from the root. The sets $\operatorname{Rec}(\rho)$, for infinite
paths $\rho$ from the root, are exactly the cyclic strongly
connected vertex sets of $H$.
\end{lemma}
\begin{proof}
The recurrent set of an infinite path is nonempty. Finiteness
implies that a tail of the path stays in this set. Occurrences
along that tail supply paths between any two recurrent vertices,
and a nonempty return supplies a cycle. Conversely, within a
finite cyclic strongly connected set one can form a nonempty
closed walk visiting every vertex. Reach the set from the root
and repeat this walk forever.
\end{proof}

\subsection{Parity: homogeneous prunings for either player}

Assign priorities $c:V\to\{0,\ldots,d\}$. Following the convention
of~\cite{EJ91}, I wins a play $\rho$ when
\[
       \max\{c(u):u\in\operatorname{Rec}(\rho)\}
\]
is even; II wins when it is odd. Put
$\epsilon_{\mathrm I}=0$ and $\epsilon_{\mathrm{II}}=1$.

\begin{theorem}[Parity homogeneous-subtree characterization]
\label{thm:ramsey-parity}
For either player $P$ and every starting vertex $v$, the following
are equivalent:
\begin{enumerate}
\item $P$ has a winning strategy from $v$.
\item $T_v$ contains a strategy subtree homogeneous for $P$.
\item There is a positional pruning $H$ for $P$ from $v$ such
      that every simple directed cycle in $H$ has maximum
      priority congruent to $\epsilon_P$ modulo $2$.
\end{enumerate}
Exactly one of the two players admits such a pruning. Its
unfolding is homogeneous for that player and its finite
representation uses at most $|V|$ vertices.
\end{theorem}
\begin{proof}
The first two conditions are equivalent by the definition of a
strategy subtree. By positional determinacy
\cite[Corollary~4.3 and Theorem~4.4]{EJ91}, a winning player has a
positional winning strategy. Let $H$ be its reachable pruning.
Every simple directed cycle of $H$ can be reached and then
repeated forever. Its maximum priority must therefore have the
winner's parity, proving the third condition.

Conversely, suppose the third condition holds, and let $\rho$ be
any infinite path in $H$. By Lemma~\ref{lem:ramsey-recurrence},
$C=\operatorname{Rec}(\rho)$ is cyclic and strongly connected.
Choose $u\in C$ of maximum priority. There is a simple directed
cycle through $u$ contained in $C$: take a shortest nonempty
return to $u$ within $C$. The maximum priority on this cycle is
exactly the maximum on $C$, so $\rho$ is won by $P$. Thus the
unfolding of $H$ is homogeneous for $P$.

Determinacy supplies a winner. Both players cannot have
homogeneous strategy subtrees for their respective outcomes,
since their two strategies generate a common infinite play.
\end{proof}

Even-homogeneous branches need not share a single maximum
recurring priority: different branches may, for example, have
maximum recurring priorities $0$ and $2$. The common feature is
the parity of that priority. Moreover, the theorem asserts the
existence of a positional homogeneous subtree; it does not assert
that every given history-dependent winning subtree contains a
positional winning subtree.

\subsection{Rabin: a contained model and a component certificate}

Return to the Rabin condition
\[
 \Phi=\bigvee_{i=1}^k\bigl(\Fin(R_i)\wedge\Inf(G_i)\bigr).
\]

\begin{theorem}[Rabin homogeneous-subtree characterization]
\label{thm:ramsey-rabin}
The following are equivalent for every starting vertex $v$:
\begin{enumerate}
\item I has a winning strategy for $\Phi$ from $v$.
\item $T_v$ contains an I-strategy subtree all of whose branches
      satisfy $\Phi$.
\item There is a positional pruning $H$ for I from $v$ such that
      every infinite path in $H$ satisfies $\Phi$.
\end{enumerate}
Whenever I wins, there exists a Rabin-homogeneous strategy subtree
represented by a subgraph of the arena with at most $|V|$ vertices.
\end{theorem}
\begin{proof}
The first two conditions are equivalent by definition, and the
third implies the second by unfolding. The substantive direction
is supplied by the linear-size model theorem
\cite[Theorem~3.2]{EJ99}. Its conclusion is that a nonempty pairs
tree automaton has an accepted model \emph{contained in} its
transition diagram. In the AND/OR representation, one transition
is selected at each retained OR-node, and all direction choices
at its selected AND-node remain. This is a positional strategy
for the Rabin player. The usual finite AND/OR encoding transfers
the statement to a finite game arena. Thus a winning I-strategy
can be replaced by a positional one, whose reachable pruning is
the required $H$.
\end{proof}

For Rabin conditions, the universal path property of $H$ also
has a finite component characterization. A strongly connected
component (SCC) below means a maximal strongly connected vertex
set of the graph currently under consideration. We call an SCC
\emph{cyclic} when it contains a directed cycle.

\begin{proposition}[Rabin component certificate]
\label{prop:ramsey-rabin-certificate}
Let $H$ be a finite rooted graph with every vertex reachable from
the root. The following are equivalent:
\begin{enumerate}
\item Every infinite path from the root satisfies $\Phi$.
\item Every cyclic strongly connected vertex set $C$ of $H$
      satisfies
      \begin{equation}\label{eq:ramsey-rabin-witness}
         \exists i\in\{1,\ldots,k\}\quad
              C\cap R_i=\varnothing\quad\text{and}\quad
              C\cap G_i\ne\varnothing.
      \end{equation}
\item $H$ admits the following finite recursive certificate.
      For each cyclic SCC $C$, choose a pair $i$ satisfying
      \eqref{eq:ramsey-rabin-witness}, delete $C\cap G_i$, and
      apply the same rule to every cyclic SCC of
      $H[C\setminus G_i]$. A branch of the decomposition ends
      when no cyclic SCC remains.
\end{enumerate}
Every successful certificate has at most $k$ labeled components
along any root-to-leaf chain.
\end{proposition}
\begin{proof}
For any infinite path $\rho$ in a finite graph,
\[
 \rho\models\Phi
 \quad\Longleftrightarrow\quad
 \exists i\;
   \bigl(\operatorname{Rec}(\rho)\cap R_i=\varnothing
     \ \wedge
     \operatorname{Rec}(\rho)\cap G_i\ne\varnothing\bigr).
\]
Lemma~\ref{lem:ramsey-recurrence} therefore proves the equivalence
of the first two conditions.

Assume the second condition. Each cyclic SCC, including every
one encountered after a deletion, is a cyclic strongly connected
vertex set of the original $H$. Hence a witnessing pair can be
chosen at every stage. The deletion removes at least one vertex,
so the recursion terminates. If pair $i$ is chosen at $C$, every
descendant component is disjoint from $G_i$. Consequently that
pair cannot be chosen again below $C$, and a chain has length
at most $k$.

Conversely, suppose the certificate exists. An infinite path
eventually stays in a cyclic SCC $C$ of $H$. Let $i$ label $C$.
If the path visits $G_i$ infinitely often, it satisfies pair $i$,
since its tail is disjoint from $R_i$. Otherwise a tail lies in
$C\setminus G_i$ and eventually stays in one of its cyclic SCCs.
Repeat the argument at that child component. A finite graph with
no cyclic SCC admits no infinite path, so this descent cannot
reach an unlabeled terminal stage. At some level the chosen
green set is visited infinitely often, witnessing $\Phi$.
\end{proof}

Combining Theorem~\ref{thm:main} with
Theorem~\ref{thm:ramsey-rabin} and
Proposition~\ref{prop:ramsey-rabin-certificate} gives the finite
graph interpretation of our formula:
\[
 \begin{split}
 v\in\Win_{\{1,\ldots,k\}}(V,\varnothing)
 \quad\Longleftrightarrow\quad
 &\text{there is a positional I-pruning from $v$}\\
 &\text{with a Rabin component certificate of depth at most $k$.}
 \end{split}
\]
Thus the fixed-point characterization and the homogeneous-subtree
characterization describe the same winning set. For parity,
the dual formulas of~\cite{EJ91} similarly recognize the roots
admitting the respective even and odd homogeneous prunings of
Theorem~\ref{thm:ramsey-parity}.

\subsection{The scope of homogeneity and the Rabin asymmetry}

Three examples on the same bipartite arena separate the claims
above. Let II own $c$, let I own $a,b$, and let the edges be
\[
           c\longrightarrow a\longrightarrow c,
       \qquad c\longrightarrow b\longrightarrow c.
\]
Only II has a choice.

First, take $R_1=R_2=\varnothing$, $G_1=\{a\}$, and
$G_2=\{b\}$. Every infinite path satisfies
$\Inf(\{a\})\vee\Inf(\{b\})$. The full unfolding is therefore
Rabin-homogeneous, even though neither pair accepts every branch:
II may always choose $a$, or always choose $b$. The quantifier
order is
\[
       \forall\rho\in[H]\;\exists i\;
            \rho\models\Fin(R_i)\wedge\Inf(G_i),
\]
and need not be $\exists i\,\forall\rho\in[H]$. Here $[H]$
denotes the infinite paths from the designated root.

Second, take $(R_1,G_1)=(\{b\},\{a\})$ and
$(R_2,G_2)=(\{a\},\{b\})$. Each simple cycle satisfies one
pair, but the path alternating between the two cycles satisfies
neither. Thus the simple-cycle certificate for parity cannot
replace the component certificate for Rabin. Condition~2 of
Proposition~\ref{prop:ramsey-rabin-certificate} quantifies over
all cyclic strongly connected vertex sets. Testing maximal SCCs
alone is also insufficient: on the same arena, the single pair
$R=\varnothing$, $G=\{a\}$ witnesses the full SCC, while the
path repeating $c,b,c$ is rejecting.

Third, take $R_1=\{a\}$, $R_2=\{b\}$, and $G_1=G_2=V$.
I's Rabin objective becomes
\[
              \Fin(\{a\})\vee\Fin(\{b\}).
\]
II wins its Streett complement by alternating $a$ and $b$.
Every positional II-strategy instead chooses one successor of
$c$ forever, and loses. Its winning strategy subtree has a
finite representation using two copies of $c$, but no winning
representation contained in the original arena. Determinacy
still supplies a homogeneous strategy subtree for the winner;
the contained-subgraph conclusion of
Theorem~\ref{thm:ramsey-rabin} applies to the Rabin player.

\subsection{Pnueli--Rosner finite witnesses and regular trees}
\label{app:pnueli-rosner}

Pnueli and Rosner make the connection with finite-state synthesis
explicit in~\cite[Section~5, p.~185]{PR89a}: a tree automaton
accepts some infinite labeling if and only if it accepts a regular
labeling. A finite-state transducer generating such a labeling
reads the environment's direction history and emits the program's
response. In the synthesis game, this gives a strategy tree all
of whose branches satisfy the specification. They attribute this
regularity fact to Hossley and Rackoff~\cite{HR72} and
Rabin~\cite{Rabin72}.

Their Proposition~2 gives a finite-tree criterion for
nonemptiness~\cite[p.~188]{PR89a}. To state it in our notation,
let the automaton have $n$ states and $k$ pairs $(R_i,G_i)$;
these are denoted $(L_i,U_i)$ in~\cite{PR89a}. For comparable
nodes $x\le y$ of a run, let $w[x,y]$ be the set of automaton
states occurring on the inclusive segment from $x$ to $y$.
The criterion is the existence of a finite input tree $E$ and
a run $w$ such that each root-to-leaf path of $E$ admits a pair $i$ and
nodes
\[
       x_0\le x_1<\cdots<x_n<x_{n+1},
\]
where the order is prefix extension and $x_{n+1}$ is the leaf
of that path in $E$, with
\[
 \begin{gathered}
       w(x_\ell)\in G_i\qquad(1\le\ell\le n+1),\\
       w[x_0,x_{n+1}]\cap R_i=\varnothing,
 \end{gathered}
\]
and, for every $j\in\{1,\ldots,k\}$,
\[
       w[x_1,x_{n+1}]\cap R_j\ne\varnothing
       \quad\Longrightarrow\quad
       w[x_0,x_1]\cap R_j\ne\varnothing.
\]
The $n+1$ selected green occurrences force repetition of an
automaton state. The last implication additionally records where
the red sets of all pairs have occurred. The witnessing pair may
depend on the path, consistently with the branchwise meaning of
homogeneity used above. Pnueli and Rosner describe the criterion
as a modification of Theorem~1 and its proof in~\cite{HR72}.

Proposition~3 of~\cite[pp.~188--189]{PR89a} checks this criterion
by constructing a finite-tree automaton with additional counters
and pointers. It gives a nonemptiness algorithm with running time
$O((nk)^{ck})$ for a constant $c$. When the language is nonempty,
the construction produces a deterministic transducer $D$
generating a regular accepted tree, with the stated bound
\[
                    |D|=O((nk)^{3k}).
\]
In the synthesis application, PR89a therefore gives an effective
finite representation of a homogeneous strategy tree. Its states
may include the auxiliary counter information. The stronger
conclusion that at most one copy of each original arena vertex
suffices, as in
Theorem~\ref{thm:ramsey-rabin}, follows from the contained-model
theorem~\cite[Theorem~3.2]{EJ99}. Our component certificate in
Proposition~\ref{prop:ramsey-rabin-certificate} describes universal
Rabin acceptance of the resulting subgraph; PR89a's finite-run
criterion is a separate characterization of automaton
nonemptiness.

\ignore{
For historical attribution, the discussion preceding
Theorem~3.2 and the proof of Theorem~4.9 in~\cite{EJ99} also
credit Emerson's 1985 work~\cite{Em85} for the contained-model
method. PR89a itself acknowledges~\cite{EJ88} as a different
algorithm yielding similar complexity
\cite[Section~8, p.~188]{PR89a}. Section~7 of~\cite{EJ99}
identifies the Pnueli--Rosner algorithm as independently developed,
subsequent to~\cite{EJ88}, and intended for synthesis applications.
}

\end{document}